# Personalised Insulin Adjustment with Reinforcement Learning: A First-in-Human Study in People with Type 1 Diabetes on Multiple Daily Injections

**Christophe Kosinski[1,4]*, MD; Maria Panagiotou[2,3]*, MSc; Lorenzo Brigato[2], PhD; Merlin Leuenberger[4], MSCs; Stephan Proennecke[4], PhD; Karim Gariani[1,4]†, MD, PhD; Stavroula Georgia Mougiakakou[2]†, PhD**

[1] Service of Endocrinology, Diabetes & Metabolism, Geneva University Hospitals, Geneva, Switzerland
[2] ARTORG Center, University of Bern, Bern, Switzerland
[3] Graduate School for Cellular and Biomedical Sciences, University of Bern, Bern, Switzerland
[4] Faculty Diabetes Centre, University of Geneva, Geneva, Switzerland
[4] Debiotech S.A., Lausanne, Switzerland
*These authors contributed equally
†These authors jointly supervised this work
Corresponding author: Stavroula Georgia Mougiakakou, stavroula.mougiakakou@unibe.ch

## Abstract

Achieving optimal glucose control remains challenging in people with type 1 diabetes (T1D) treated with multiple daily injections. We evaluated an Adaptive Basal-Bolus Advisor (ABBA), a reinforcement learning-based system for personalised insulin adjustment, in a first-in-human single-center feasibility study following prior in-silico validation. Adults with T1D underwent 2 weeks of standard care followed by 2 weeks using ABBA. During the intervention, ABBA generated basal and bolus recommendations from manually entered glucose values and estimated carbohydrate intake; continuous glucose monitoring (CGM) was worn throughout; standard care CGM data were used for ABBA initialisation and post-trial outcome assessment, but not for real-time dosing recommendations. The study enrolled 16 participants, 13 were analysed. Among 12 participants with evaluable adherence, the mean overall adherence was $70.7 \pm 20.1\%$, and 7 met the sufficient-adherence threshold ($\geq 75\%$). Across all analysed participants, time in range increased by $1.5 \pm 8.6\%$, while time above range $>10.0$ mmol/L and $>13.9$ mmol/L decreased by $1.8 \pm 9.3\%$ and $1.6 \pm 9.5\%$, respectively, with stable time below range; none of these changes were statistically significant. Improvements were more pronounced in participants with sufficient adherence (time in range $+5.4 \pm 7.2\%$; time above range $>10.0$ mmol/L $-5.0 \pm 7.9\%$). Exploratory and post-hoc analyses indicated that adherence and structured disagreement patterns may influence system performance. No adverse events or device-related safety concerns were reported. These findings support further evaluation in larger, longer controlled studies.

# Introduction

Achieving optimal glucose control remains a major challenge for people with type 1 diabetes (T1D) despite substantial advances in insulin therapy and glucose-monitoring technologies [1, 2]. Multiple daily injection therapy (MDI) remains widely used in real-world settings and requires people with diabetes to repeatedly adjust basal and prandial insulin doses based on glucose values, meal carbohydrate content, anticipated physical activity, and prior insulin exposure [3-6]. Inaccurate insulin titration may lead to both hyper- and hypoglycaemia, while intra- and inter-individual variability in insulin requirements makes dose optimisation particularly difficult in everyday life [2]. Although continuous glucose monitoring (CGM) and automated insulin delivery systems have improved diabetes care, access to these technologies remains uneven because of cost, reimbursement, and broader health inequities, leaving many individuals outside advanced technology pathways [3, 7-10]. This creates a need for accessible decision-support strategies for underserved populations who continue to rely on MDI and sparse glucose input.

More broadly, diabetes care has become an important area for the clinical translation of digital and artificial intelligence (AI)-based decision support systems [9, 11]. Several digital tools and algorithm-driven approaches have been developed to support insulin dosing, ranging from bolus calculators and titration aids to more advanced adaptive decision-support systems [12-18]. These approaches have shown promise, but many remain rule-based or only partially personalised, highlighting the need for systems that can continuously adapt to the individual’s evolving glycaemic response [19, 20].

Among AI methods, reinforcement learning (RL) is particularly attractive for insulin adjustment because it is designed for sequential decision-making problems in which actions influence future outcomes [9]. In diabetes, RL can iteratively adapt insulin recommendations according to observed glucose responses, aiming to improve glycaemic control over time while balancing the competing risks of hyper- and hypoglycaemia [21-29]. A growing body of work has therefore explored RL-based insulin recommendation systems, but most studies have remained limited to in-silico validation [21-29]. Although outpatient clinical evidence is emerging, published studies remain limited in number and consists mainly of proof-of-concept, inpatient, or short-duration outpatient studies in heterogeneous clinical settings, including type 2 diabetes insulin titration and decision-support systems for people with T1D on intensive insulin therapy [30-34].

The Adaptive Basal-Bolus Advisor (ABBA) is an RL-based insulin decision-support system developed to personalise basal and bolus insulin recommendations [21-24]. ABBA was initially designed for use with CGM and insulin-pump therapy and was subsequently extended to support sparse glucose measurements from self-monitoring of blood glucose (SMBG) and flash glucose monitoring (FGM), as well as insulin-pen users [21-24], effectively enabling a more holistic and flexible decision-support approach across different data availability settings. Importantly, ABBA has previously been validated in-silico in both type 1 and type 2 diabetes, with longer simulation studies suggesting favourable effects on glycaemic outcomes over time [24]. However, despite this in-silico validation, clinical feasibility data for ABBA in outpatient MDI-treated adults with T1D have not yet been established.

Against this background, the present study aimed to evaluate the clinical feasibility of ABBA in adults with T1D treated with MDI, which is currently integrated into a smartphone application. Specifically, we assessed adherence to ABBA-generated insulin recommendations during short-term outpatient use and explored associated changes in CGM-derived glycaemic metrics. CGM was used for monitoring, initialisation, and evaluation purposes only and was not used as input to ABBA for insulin recommendations. This study was intended as a bridge between prior in-silico validation and a longer-term controlled clinical evaluation of RL-based insulin decision support in routine diabetes self-management.

# Methods

## ABBA

In this study, we deployed a smartphone application embedding ABBA, an RL-based algorithm designed to personalise two specific insulin-dosing decisions in adults with diabetes treated with MDI and sparse glucose measurements: (1) the once-daily basal insulin dose and (2) the meal-specific bolus insulin dose for breakfast, lunch, and dinner.

For bolus dosing, ABBA does not replace the standard bolus calculator. Instead, it personalises two components of that calculation: the meal-specific insulin-to-carbohydrate ratio (ICR) and a physiologic state (PS) factor that scales the bolus according to recent glycaemic response. The final bolus recommendation is calculated as:

$$Bolus\ dose = \left(\frac{CHO}{ICR} + \frac{G_C - G_T}{CF}\right) \cdot PS - IOB$$

where $Gc$ is the current glucose level, $G_T$ is the target glucose level, $CHO$ is the amount of carbohydrates in the meal (g), ICR is the carbohydrate-to-insulin ratio, $CF$ is the correction factor, $PS$ is the physiologic state factor that we introduced, inspired by Schmidt et al. [35], and $IOB$ is the insulin-on-board. ABBA adapts the PS factor based on changes in the individual’s glycaemic profile. In practice, PS is determined based on post-prandial glucose levels from the corresponding time on the previous day. Basal insulin is adjusted separately once daily before the basal injection. Thus, the clinical decision influenced by ABBA is the size of the basal dose and the size of each meal bolus, rather than treatment choice or injection timing.

This differs from standard care, in which basal insulin, ICR, and CF are typically prescribed by the clinician and then adjusted manually by trial and error. By contrast, ABBA updates insulin recommendations iteratively based on each participant’s glycaemic response over time. In the present feasibility study, ABBA’s policy parameters were initialised using each participant’s two-week control-phase CGM and insulin data and were subsequently adapted during the intervention phase. During the intervention phase, ABBA used only the manually entered glucose measurements from the application as input. Participants were instructed to enter into ABBA at least five glucose measurements per day using either SMBG or FGM. To get a bolus insulin suggestion from ABBA, the algorithm requires a glucose measurement before the meal, together with the amount of CHO. In addition, for the basal insulin recommendation, it requires the fasting glucose and a glucose before sleeping.

The learning algorithm is run on each main meal based on the glucose data from the previous day’s main meal, and on each basal-dose insulin request. The algorithm updates the ICR and the PS value after each corresponding main meal. Six agents are assigned to both the ICR and PS: two for breakfast, two for lunch, and two for dinner. The basal insulin is adjusted before injection using real-time prediction, and a single agent is used.

## Actor-Critic Agents

We used a model-free actor–critic RL approach because insulin dosing is a sequential decision problem with delayed glucose responses, sparse glucose sampling, and strict safety constraints. The state space consisted of summary features describing recent glycaemic excursions. For the bolus agents, the state was derived from glucose measurements after the corresponding meal, summarised as hyper- and hypoglycaemic excursion features. For the basal agent, the state additionally incorporated overnight information by comparing bedtime and morning glucose patterns. ABBA therefore learned from glucose-response patterns rather than from a full physiological model.

The action space consisted of continuous adjustments to the participant’s current insulin-dosing parameters. For bolus dosing, the agents updated the meal-specific ICR and PS. For basal dosing, the basal agent updated the daily basal insulin recommendation. The output shown to the participant was therefore a concrete insulin recommendation, and for transparency, we also show the updated effective ICR (ICR/PS) and CF (CF/PS).

The reward function was implemented as a cost function based on subsequent glycaemic excursions outside the target range. In accessible terms, the algorithm was rewarded when glucose remained closer to the target and penalised when glucose moved into hypo- or hyperglycaemic ranges. In the T1D setting used here, hypoglycaemia was weighted more heavily than hyperglycaemia, reflecting the clinical priority of avoiding unsafe low-glucose events. The critic estimated the longer-term consequences of recent dose adjustments, and the actor updated the policy in the direction expected to reduce future weighted glucose excursions. Learning was online and individual-specific: ABBA updated its participant-specific policy parameters after each main meal for bolus-related adaptation and once daily for basal adaptation.

ABBA had been developed in Python and validated in-silico before this first clinical feasibility study. A detailed mathematical description of the algorithm and its prior in-silico validation have been reported previously [24].

## Safety Rules and Human Oversight

To increase the safety of the algorithm, new parameter recommendations were confined to be within $[Initial_{value}/2, Initial_{value} \cdot 2]$ of the initial prescript ICR value and the initial PS value (was 1). To ensure safety, the basal insulin action is set to at least 25% of the previous day’s total daily dose (TDD).

ABBA recommendations were displayed to participants via the study smartphone application solely for decision support. Insulin dosing decisions remained at the participant's discretion throughout the intervention phase, allowing recommendations to be followed, modified, or ignored. Participants also wore CGM sensors with clinically significant relevant hypo- (<3.1 mmol/L) and hyperglycaemia (>13.9 mmol/L) alarms as an additional safety layer during the study. However, the CGM data were used for ABBA initialisation and post-trial outcome assessment, but not for real-time dosing recommendations during the intervention phase. Potentially inappropriate recommendations were therefore mitigated through a combination of bounded algorithm outputs, participant oversight, and independent glucose safety monitoring.

## Study Design and Participants

The clinical investigation was approved by the Geneva Ethics Committee (Swissethics BASEC ID: 2024-D0075) and Swissmedic (Swissmedic Authorisation Number: 102733344). All participants provided written informed consent. This was a prospective, monocentric feasibility study conducted at Geneva University Hospital, HUG, Switzerland. All procedures involving human participants were performed in accordance with the ethical standards of the institutional and canton's research committee and with the Declaration of Helsinki and its later amendments. The study followed a two-phase design:

- **Phase 1 (control phase):** participants continued standard care for 2 weeks while CGM was worn in parallel. During this phase, ABBA served as an electronic diary and collected glucose and insulin dose data required for participant-specific initialisation.

- **Phase 2 (intervention phase):** participants used ABBA for 2 weeks. During this phase, ABBA generated basal and bolus insulin dose recommendations based on participant-entered glucose values, SMBG or FGM, and meal CHO estimates, while final insulin-dosing decisions remained at the participant's discretion.

Eligible participants were adults (≥18 years) with T1D, on MDI therapy for ≥18 months, and proficient in self-management. All participants were required to provide written informed consent, accept the use of a CGM device for data collection, and rely on either SMBG or FGM to guide day-to-day insulin therapy. They had received training in CHO counting during previous routine outpatient consultation, and all had been to undergo an assessment to verify their ability to accurately estimate the CHO content of their meals, using standardised approaches including questionnaires [36]. Additional criteria included the ability to use Android smartphones and fluency in French. Exclusion criteria included HbA1c >9% at a recent visit (<3 months before inclusion), pregnancy, hypoglycaemia unawareness, concurrent medications that could influence glucose (e.g., oral and injectable non-insulin glucose-lowering agents, corticosteroids), frequent driving requiring intensified monitoring, or mental disabilities. Sixteen participants were enrolled.

No modifications to standard care were introduced beyond ABBA’s suggestions. For the activity recordings, a Withings [ScanWatch Light] (Withings SA, France) smartwatch was also provided. The overall study workflow and ABBA decision-support architecture, including participant-entered inputs, smartwatch-derived contextual information, and the two study phases, are illustrated in ***Figure 1***.

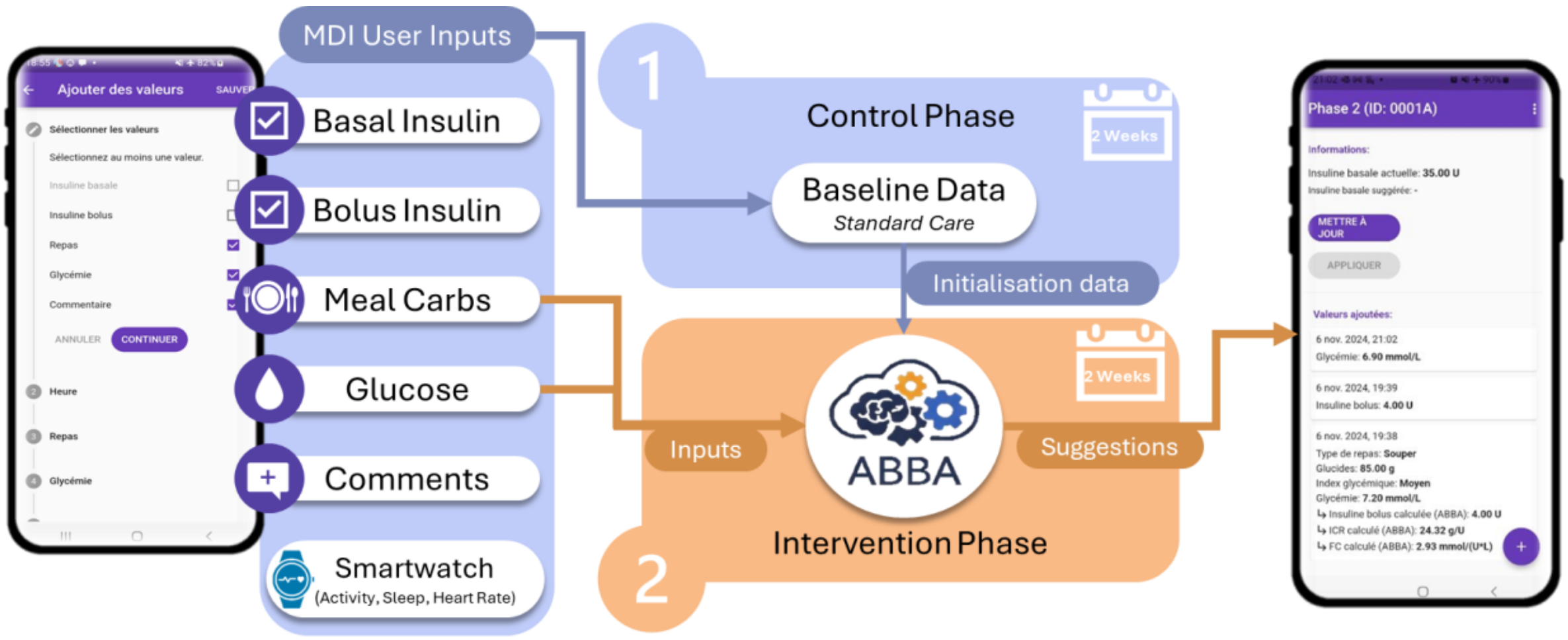

***Figure 1.*** *Study design and conceptual workflow of the Adaptive Basal-Bolus Advisor (ABBA). Participants with type 1 diabetes treated with multiple daily injections (MDI) entered basal insulin, bolus insulin, glucose values obtained by self-monitoring of blood glucose (SMBG) or flash glucose monitoring (FGM), meal carbohydrate content, and contextual comments into the smartphone application. Activity- and sleep-related information was additionally recorded using a Withings smartwatch. For insulin dose adaptation, ABBA used participant-entered glucose values and meal carbohydrate information to generate personalised basal and bolus insulin dose recommendations displayed in the mobile application, while contextual and wearable-derived information was recorded as part of the overall study workflow.*

## Procedures

Potential participants were screened during routine follow-up visits at the diabetes clinic in the HUG. After eligibility confirmation and written informed consent, participants attended a baseline visit (day 0), an intermediate visit approximately 14 days later, and a final visit approximately 28 days later. A delay of up to 2 days was allowed for the intermediate visit; if this occurred, the final visit was delayed by the same interval to ensure that both study phases lasted at least 14 days.

At the baseline visit, participants received the study smartphone with the ABBA application pre-installed. ABBA was installed on Android smartphones (Samsung Galaxy A14), provided during the study. Participants were trained in using the application and the study procedures. A CGM device (Dexcom G7, Dexcom, San Diego, CA, USA) was initiated and used throughout the study for supervision and safety monitoring. The participant’s study identifier and baseline treatment parameters, including the prescribed basal insulin dose, ICR, and CF, were entered into the application. Participants were instructed to continue their usual insulin therapy and to use either SMBG or FGM for day-to-day treatment decisions. During the study, they were asked to record glucose values, meal CHO estimates, basal and bolus insulin doses, and relevant events such as physical activity, illness, stress, sleep-related factors, and hypoglycaemia corrections in the application. Glucose measurements were encouraged at awakening, before meals, before snacks when relevant, and before sleep.

At the intermediate visit, CGM data from **Phase 1** were downloaded, pseudonymised, and transferred to the study smartphone to initialise ABBA using each participant’s control-phase glucose and insulin data.

During **Phase 2**, participants continued to record glucose values, meal CHO content, and insulin doses in the application. Before insulin administration, participants first determined their own dose according to usual practice and entered it into the application. ABBA then generated a suggested basal dose once daily and meal-related bolus suggestions when CHO intake was entered. CGM data were not used as input to ABBA during this phase. Participants remained free to follow, modify, or ignore the ABBA recommendation, and all final dosing decisions remained under participant control.

At the final visit, all study data were downloaded, study devices were returned, and participants completed a feedback questionnaire on usability and acceptability. CGM data collected over the 4 weeks were used for endpoint assessment, with week 2 as the control condition and week 4 as the intervention condition. Throughout the study, CGM alarms for clinically significant hypo- and hyperglycaemia served as an additional safety layer, and adverse events and device deficiencies were recorded at follow-up visits.

# Outcomes

## Primary endpoint

The primary endpoint was adherence to ABBA insulin dose recommendations during the intervention phase. Adherence was defined as the proportion of ABBA recommendations that were followed, calculated as follows:

$$Adherence(\%) = \frac{number\ of\ followed\ suggestions}{total\ suggestions} \cdot 100$$

An ABBA recommendation was considered followed when the participant-administered dose differed by no more than 20% from the ABBA-suggested dose and was delivered within a time window of -1 to +120 minutes relative to the recommendation timestamp and prior to the next insulin recommendation. Adherence was calculated separately for bolus and basal insulin and summarised as the mean weekly value across the two-week intervention period. Mean overall adherence was defined as the mean of bolus and basal adherence when both were available. Sufficient adherence was predefined as a mean overall adherence ≥75%.

### *Post-hoc analysis of bolus insulin recommendations by ABBA*

We performed a post-hoc main meal-level event analysis to characterise when participant-delivered bolus insulin differed from ABBA-recommended bolus doses. For each ABBA bolus suggestion during the intervention phase, the participant-delivered bolus was aggregated within a prespecified post-suggestion window as defined above.

For each matched event, dose-direction disagreement was defined as:

- **Close to ABBA,** defined as a delivered bolus within ±20% of the recommendation;
- **Lower or Higher** insulin than the ABBA suggestion, further stratified by context:
  a) presence of physical activity within 120 min post-suggestion (+ **Activity**), or
  b) no post-suggestion activity with CHO intake ≥50 g or <50 g (**+ CHO ≥ 50 g** or **+ CHO <50 g**).

For this post-hoc analysis, a pragmatic threshold of 50g CHO was used to distinguish lower- from higher-CHO meal contexts. This threshold was chosen to create interpretable categories of meal size while preserving sufficient numbers of events per category; it should therefore be interpreted as an analytical grouping variable rather than a validated clinical cut-off. Activity types recorded by the smartwatch in the dataset included walking, cycling, swimming, running, dancing, boxing, indoor running, multisport, and other. To explore potential reasons for disagreement, participant-level heatmaps were generated separately for breakfast, lunch, and dinner, reporting the proportion of events in each predefined category.

## Secondary endpoint

Secondary endpoints included the calculation of time in range (TIR, 70–180 mg/dL or 3.9–10 mmol/L), time below range I (TBR I, less than 70 mg/dL or 3.9 mmol/L), time below range II (TBR II, less than 54 mg/dL or 3.0 mmol/L), time above range I (TAR I, greater than 180 mg/dL or 10 mmol/L), and time above range II (TAR II, greater than 250 mg/dL or 13.9 mmol/L) during week 2 (Phase 1) and week 4 (Phase 2).

Statistical analyses were primarily descriptive, in keeping with the feasibility design and limited sample size. Continuous variables are presented as mean ± standard deviation unless otherwise stated. Within-subject comparisons between week 2 (Phase 1) and week 4 (Phase 2) were explored using paired t-tests when normality assumptions were met and Wilcoxon signed-rank tests otherwise. All tests were two-sided and P values $<0.05$ were considered nominally significant. No adjustment for multiple comparisons was applied.

### *Exploratory analysis of adherence influence*

As an exploratory secondary analysis, we examined whether adherence to ABBA dose recommendations was associated with glycaemic response during the intervention phase. For each participant, changes in CGM-derived metrics were calculated as week 4 minus week 2 for TIR, TBR I, TBR II, TAR I, and TAR II. Associations between the overall mean adherence to ABBA recommendations and these change scores were assessed in the 12 participants with available paired data using Pearson’s correlation coefficient ($r$) and Spearman’s rank correlation coefficient ($\rho$), with two-sided P values. Given the feasibility design, limited sample size and exploratory intent of this analysis, results were intended to identify potential signals of association. No adjustment for multiple comparisons was applied, and findings meeting $P < 0.05$ were interpreted as nominally significant only.

## Tertiary endpoints

Tertiary endpoints included detailed analyses of CGM data, such as glucose area under the curve (AUC) [37], mean and median glucose, glucose variability, maximum range, low and high blood glucose indices (LBGI and HBGI) [38], mean amplitude of glucose excursions (MAGE) [39], and the coefficient of variation (CV). The number of excursions into hypoglycaemic ($\geq 3$ consecutive readings of glucose $\leq 3.9$ mmol/L with duration $\geq 15$ minutes) and hyperglycaemic ($\geq 3$ consecutive readings of glucose $\geq 10.0$ mmol/L with duration $\geq 15$ minutes) ranges, including clinically significant hypoglycaemia episodes ($\geq 3$ consecutive readings of glucose $\leq 3.0$ mmol/L with duration $\geq 15$ minutes) and clinically significant hyperglycaemia ($\geq 15$ consecutive readings of glucose $\geq 13.9$ mmol/L with duration $\geq 75$ minutes), was also recorded. Insulin-related endpoints comprised mean daily doses of rapid-acting, long-acting, and total insulin, along with their variability. Dietary intake was assessed by measuring CHO intake reported by the participants, calculating the total grams and the average CHO content per meal. The secondary endpoint statistical approach was also used for the tertiary endpoints.

In addition, usability and participant satisfaction were explored via structured questionnaires. For the analysis of the questionnaires, we split the participants into two groups:

- Group A: participants with sufficient adherence, defined as mean overall adherence ≥75%;
- Group B: participants with insufficient adherence, defined as mean overall adherence <75%.

# Results

Sixteen participants with T1D were recruited. All completed the study except one, who was excluded after failing the first phase three times. Two additional participants were excluded from the analysis due to an erroneous initial basal insulin prescription and a technical issue, resulting in data loss. Average baseline characteristics are summarised in **Table 1** (details in **Supplementary Table 1)**.

| | Age (years) | Gender (Female %) | Diabetes Duration (years) | BMI ($kg/m^2$) | Baseline HbA1c (%) | TDD (U/day) |
| --- | --- | --- | --- | --- | --- | --- |
| **Mean (SD)** | 32.6 (13.8) | 40(0.5) | 10.4 (10.1) | 24.3 (3.8) | 7.4 (0.9) | 40.8 (16.4) |

***Table 1.*** *Baseline demographic and clinical characteristics of study participants. TDD: total daily dose*

## Primary endpoint

Among the 13 analysed participants, mean bolus adherence was 54.2 ± 23.9%. Among the 12 participants with evaluable basal recommendations, mean basal adherence was 86.6 ± 21.9% and mean overall adherence was 70.7 ± 20.1%. One participant (P01) never requested a basal insulin recommendation, therefore was excluded from the calculation of the basal insulin adherence and thus from the mean overall adherence.

To contextualise whether participants met the prespecified sufficient-adherence threshold, adherence was additionally summarised according to whether mean overall adherence was ≥75%. In the subgroup with mean overall adherence ≥75% (n=7), mean overall adherence was 83.0 ± 4.2%, with mean bolus insulin adherence of 70.9 ± 14.2% and mean basal insulin adherence of 95.2 ± 8.7%. The remaining five participants had a mean overall adherence below 75% with 61.9%, 72.5%, 30.57%, 71.1%, and 30.77%.

## Post-hoc analysis of bolus insulin recommendations by ABBA

Across meal-specific analyses, agreement with ABBA remained the largest single category, but directional deviations were frequent and predominantly toward lower delivered bolus doses. For breakfast (n=140), 48.6% of events were close to ABBA, 31.4% were lower, and 20.0% were higher. For lunch (n=163), 50.9% were close, 30.1% lower, and 19.0% higher. For dinner (n=157), 56.1% were close, 31.8% lower, and 12.1% higher. ***Figure 2*** shows that lower than suggested dosing frequently co-occurred with higher CHO context (≥50 g): 17.9% of breakfast events, 18.4% of lunch events, and 24.2% of dinner events. In contrast, higher than suggested dosing with ≥50 g CHO context was uncommon (1.4% at breakfast, 3.1% at lunch, 2.5% at dinner). Higher than suggested events were observed more often in <50 g contexts (12.1% at breakfast, 11.7% at lunch, 8.9% at dinner). Activity context was associated with a lower insulin dose than ABBA suggestion (5.7% at breakfast, 6.1% at lunch, 3.8% at dinner), than with higher than suggested delivery. Taken together, the observed disagreement is structured rather than random: participants more often reduced than increased bolus relative to ABBA, and this directionality varied by meal and CHO context.

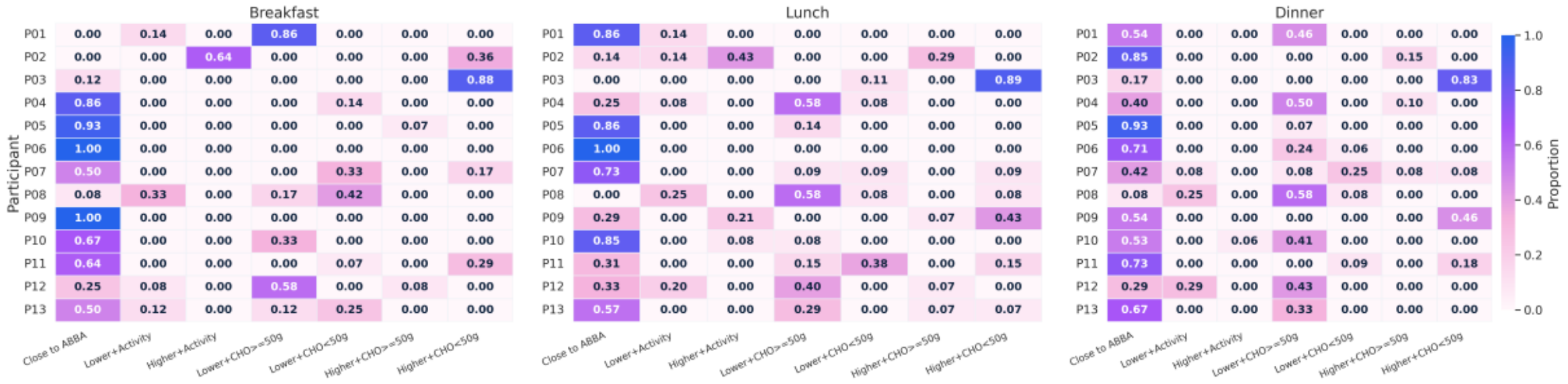

***Figure 2.*** *Meal-specific participant heatmaps showing the proportion of ABBA suggestion events in each category (breakfast, lunch, dinner): Close to ABBA (dose within +/-20% of ABBA’s recommendation), Lower/Higher + Activity (dose lower/higher than ABBA with activity within 120 min), and Lower/Higher + CHO bins (CHO >=50 g or <50 g, only when no activity occurred within 120 min). Rows are participants and columns are mutually exclusive event categories; colour intensity and in-cell values indicate per-participant proportions (0-1).*

## Secondary endpoint

Comparisons of CGM-derived outcomes between the control phase (week 2) and the intervention phase (week 4) are shown in ***Figure 3***. TIR improved slightly (+1.5 ± 8.6 %), while both TAR I (-1.8 ± 9.3) and TAR II (-1.6 ± 9.5) decreased modestly. TBR I (+0.3 ± 3.0%) remained stable, with no increase in TBR II (0.1 ± 0.6%). None of these changes reached statistical significance. No adverse events or device-related safety concerns were reported.

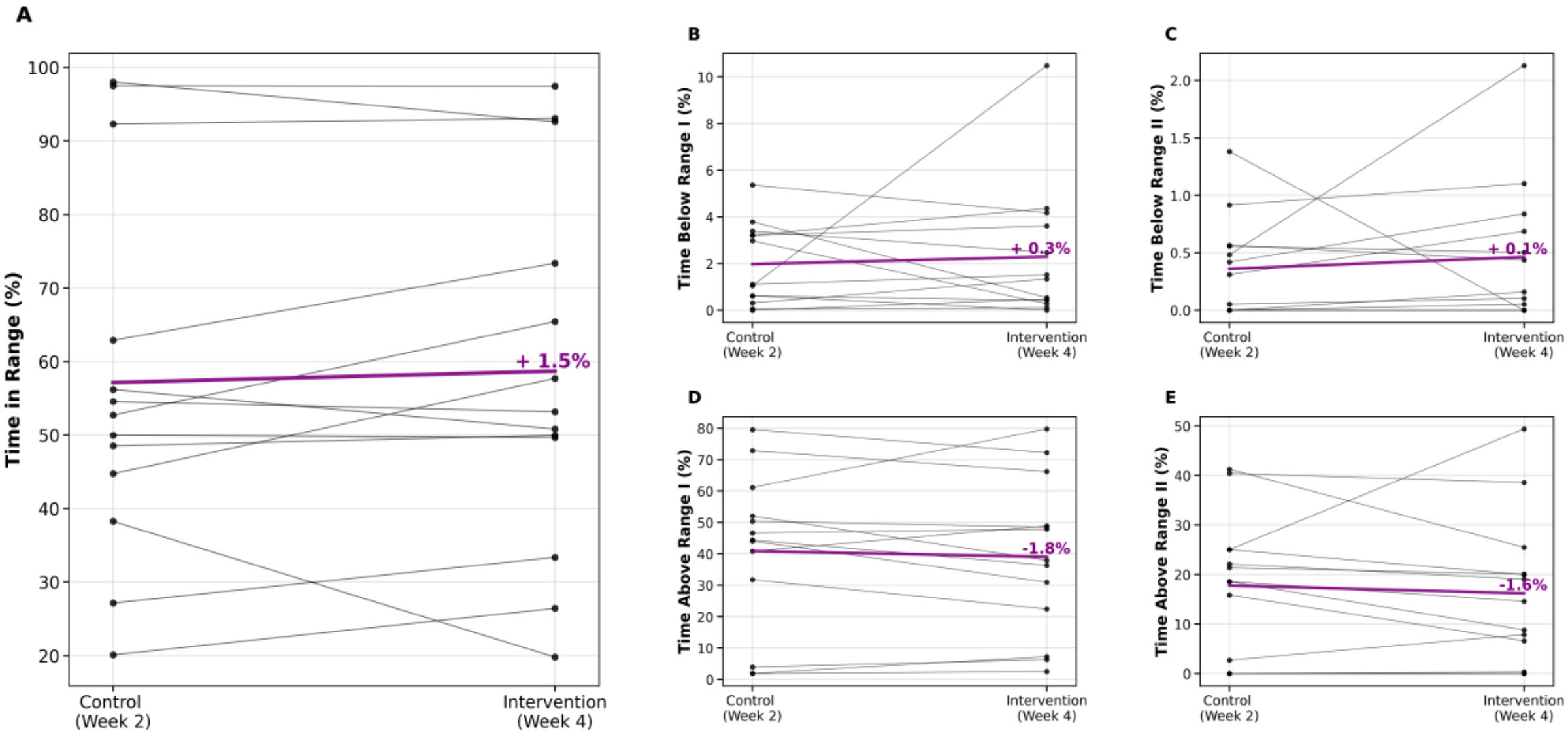

***Figure 3.*** *Individual participant trajectories for CGM outcomes under standard care (week 2) and ABBA intervention (week 4). (A) Time in range (70–180 mg/dL). (B) Time below range I (<70 mg/dL). (C) Time below range II (<54 mg/dL). (D) Time above range I (>180 mg/dL). (E) Time above range II (>250 mg/dL). Black lines represent individual trajectories, while the purple line shows the group mean.*

| Outcome | | P01 | P02 | P03 | P04 | P05 | P06 | P07 | P08 | P09 | P10 | P11 | P12 | P13 |
|---|---|---|---|---|---|---|---|---|---|---|---|---|---|---|
| **TIR, %** | **Week 2** | 97.5 | 62.9 | **54.6** | 27.2 | 20.1 | 52.7 | **50.0** | **38.3** | **98.0** | 92.3 | **56.2** | 48.5 | 44.7 |
| | **Week 4** | 97.5 | **73.4** | 53.2 | **33.4** | **26.4** | **65.4** | 49.7 | 19.8 | 92.6 | **93.1** | 50.8 | **49.9** | **57.7** |
| | **Absolute Difference** | -0.1 | **+10.5** | -1.4 | **+6.2** | **+6.2** | **+12.7** | -0.3 | -18.5 | -5.4 | **+0.8** | -5.4 | **+1.4** | **+13.0** |
| **TBR I, %** | **Week 2** | 0.6 | 5.4 | **1.0** | **0.0** | **0.3** | **3.2** | 3.4 | 0.6 | 0.1 | 3.8 | 3.0 | **1.1** | **3.2** |
| | **Week 4** | **0.0** | **4.2** | 10.5 | 0.5 | 1.3 | 3.6 | **2.5** | **0.4** | 0.1 | **0.5** | **0.3** | 1.5 | 4.4 |
| | **Absolute Difference** | **-0.6** | **-1.2** | +9.4 | +0.5 | +1.0 | +0.4 | **-0.9** | **-0.2** | +0.1 | **-3.2** | **-2.7** | +0.4 | +1.1 |
| **TBR II, %** | **Week 2** | 0.0 | **0.3** | **0.4** | **0.0** | 0.1 | **0.9** | 0.6 | **0.0** | 0.0 | 0.0 | 1.4 | 0.6 | **0.5** |
| | **Week 4** | 0.0 | 0.7 | 0.8 | 0.1 | 0.1 | 1.1 | **0.4** | 0.2 | 0.0 | 0.0 | **0.0** | **0.5** | 2.1 |
| | **Absolute Difference** | 0.0 | +0.4 | +0.4 | +0.05 | +0.05 | +0.2 | **-0.1** | +0.2 | 0.0 | 0.0 | **-1.4** | **-0.1** | +1.6 |
| **TAR I, %** | **Week 2** | **1.9** | 31.7 | 44.4 | 72.8 | 79.6 | 44.1 | **46.6** | **61.1** | **1.9** | **3.4** | **40.8** | 50.4 | 52.0 |
| | **Week 4** | 2.5 | **22.5** | **36.3** | **66.2** | **72.2** | **31.0** | 47.9 | 79.8 | 7.3 | 6.4 | 48.9 | **48.5** | **37.9** |
| | **Absolute Difference** | +0.7 | **-9.3** | **-8.1** | **-6.7** | **-7.4** | **-13.1** | +1.2 | +18.7 | +5.4 | +2.5 | +8.1 | **-1.8** | **-14.1** |
| **TAR II, %** | **Week 2** | 0.0 | **2.7** | 25.0 | 40.4 | 41.2 | 15.9 | 22.1 | **25.0** | 0.0 | **0.0** | 18.6 | 21.4 | 18.6 |
| | **Week 4** | 0.0 | 7.9 | **20.0** | **38.6** | **25.5** | **6.6** | **19.1** | 49.4 | 0.0 | 0.3 | **14.6** | **20.1** | **8.8** |
| | **Absolute Difference** | 0.0 | +5.1 | **-5.0** | **-1.8** | **-15.7** | **-9.3** | **-3.1** | +24.4 | 0.0 | 0.3 | **-4.0** | **-1.3** | **-9.7** |
| **Bolus Adherence** | | 48.0 | 60.4 | 23.8 | 45.1 | 90.5 | 88.1 | 51.5 | 11.1 | 69.8 | 71.6 | 54.8 | 25.8 | 64.6 |
| **Basal Adherence** | | NA | 100 | 100 | 100 | 87.5 | 78.6 | 100.0 | 50.0 | 100.0 | 100.0 | 87.5 | 35.7 | 100.0 |
| **Mean Overall Adherence** | | NA | **80.2** | 61.9 | 72.5 | **89.0** | **83.3** | **75.7** | 30.6 | **84.9** | **85.8** | 71.1 | 30.8 | **82.3** |

***Table 2.** Per-participant glycaemic outcomes during standard care (week 2) and the ABBA intervention phase (week 4), together with bolus, basal, and mean overall adherence to ABBA recommendations during the intervention period. For TIR, higher values indicate improvement; for TBR I, TBR II, TAR I and TAR II, lower values indicate improvement. The more favourable value for each participant and metric is highlighted in bold, and green text indicates improvement and red indicates decline from week 2 (control phase) to week 4 (intervention phase). Mean overall adherence was calculated as the mean of bolus and basal adherence when both were available; NA indicates not evaluable.*

**Table 2** illustrates the glycaemic response during the intervention phase. Descriptively, participants with higher adherence to ABBA recommendations tended to show more favourable changes in glycaemic control, most commonly through increases in TIR and/or reductions in hyperglycaemia-related metrics (TAR I and TAR II), whereas participants with lower adherence showed smaller, inconsistent, or less favourable changes. This pattern was particularly apparent for overall adherence, with the least adherent participants contributing several of the least favourable glycaemic trajectories. If we restrict the analysis to participants with sufficient adherence (n=7), as a meaningful assessment of the algorithm requires sufficient follow-up of its recommendations, TIR improved by $+5.4 \pm 7.2\%$, while both TAR I and TAR II decreased by $-5.0 \pm 7.9\%$ and $-4.6 \pm 7.2\%$, respectively. TBR I ($+0.4 \pm 1.5\%$) and TBR II ($+0.3 \pm 0.6\%$) increased slightly. Statistical significance was not observed.

## Exploratory analysis of adherence influence

**Adherence.** Exploratory analyses suggested that greater adherence to ABBA recommendations was associated with more favourable changes in glycaemic control, primarily through improvement in TIR and reduction in TAR I and II. Higher adherence was associated with a greater increase in TIR (Pearson $r = 0.585$, $P = 0.046$; Spearman $\rho = 0.427$, $P = 0.167$) and a greater decrease in TAR II (Pearson $r = -0.626$, $P = 0.030$; Spearman $\rho = -0.308$, $P = 0.331$). A similar directional trend was observed for TAR I, although this did not reach nominal significance (Pearson $r = -0.490$, $P = 0.106$; Spearman $\rho = -0.287$, $P = 0.366$). No clear associations were observed between adherence and hypoglycaemia-related metrics, including TBR I (Pearson $r = -0.169$, $P = 0.600$; Spearman $\rho = -0.021$, $P = 0.948$) and TBR II (Pearson $r = 0.115$, $P = 0.723$; Spearman $\rho = 0.032$, $P = 0.923$). Although two Pearson correlations reached nominal significance, the small sample size, absence of multiplicity adjustment and lack of concordance with Spearman analyses indicate that these findings should be interpreted cautiously as preliminary and hypothesis-generating. These observations are descriptive and do not establish causality. However, they suggest that the potential benefit of ABBA is more likely to emerge when its recommendations are followed sufficiently (***Figure 4***).

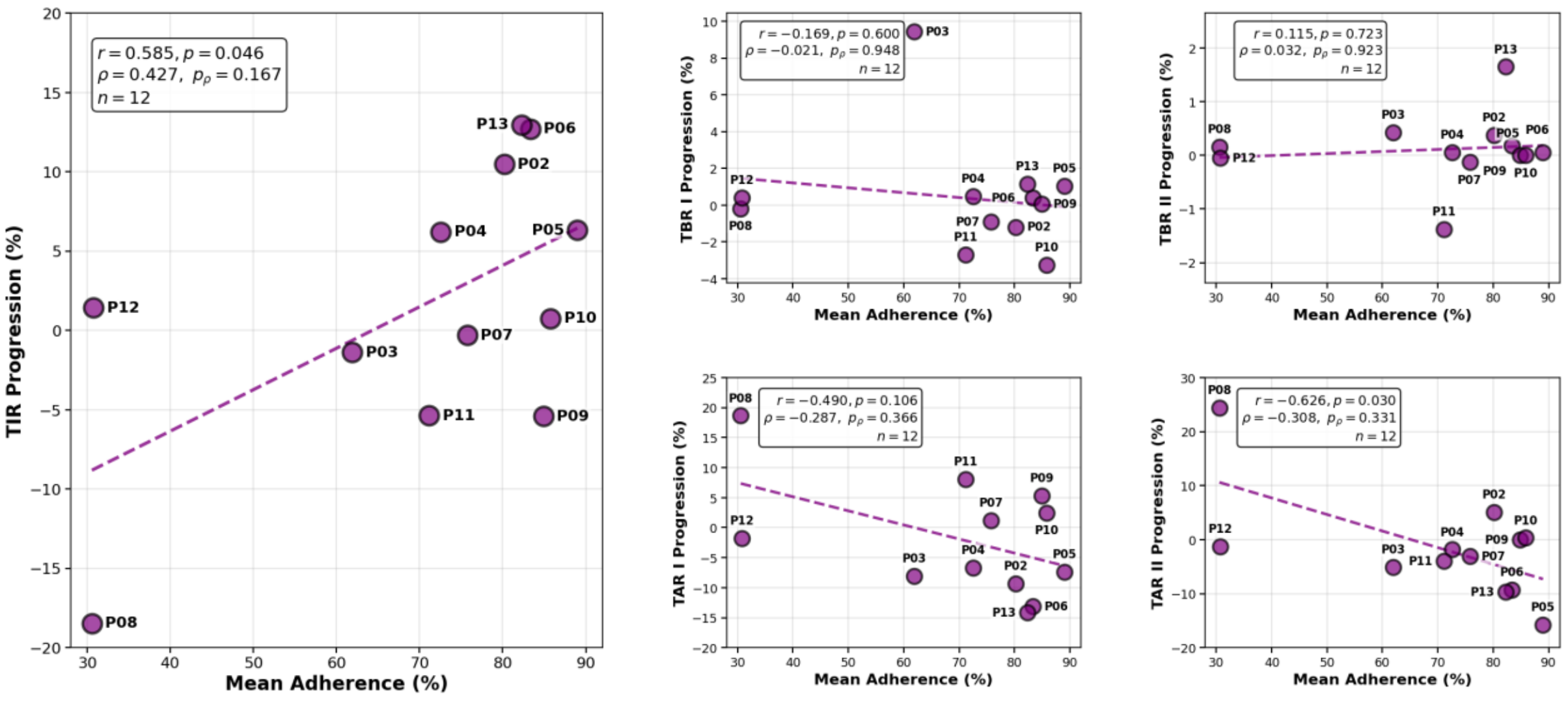

***Figure 4**. Scatterplots of mean adherence to ABBA dose recommendations and progression in glycaemic outcomes between week 2 (control) and week 4 (intervention). Panels show correlations between adherence and (A) change in time in range, (B) time below range I, (C) time below range II, (D) time above range I, and (E) time above range II. Each dot represents one participant. Across all panels, Pearson’s correlation coefficient ($r$) and Spearman’s rank correlation coefficient ($\rho$), together with their respective p-values, are reported to assess linear associations and potential monotonic relationships. Dashed lines indicate linear regression fits. P01 is excluded from the calculation of the mean overall adherence, because never requested basal insulin; thus, is excluded from this plot as well.*

**Updates of Insulin Parameters.** ***Figure 5*** shows the evolution of ABBA-adapted insulin parameters during the intervention phase. Across participants, ABBA progressively adjusted both bolus-related parameters (effective ICR) and basal insulin, consistent with the adaptive behaviour of the RL algorithm. For several participants, particularly at lunch and dinner, effective ICR and CF progressively decreased, in some cases by 40-60% from baseline. Basal insulin adjustments showed heterogeneous trajectories, with some participants exhibiting gradual increases over time (***Supplementary Figure 1***).

In certain cases, parameter drift was observed when participants did not follow ABBA recommendations. For example, participant P12 showed progressive reductions in effective bolus parameters, coinciding with persistent hyperglycaemia, as reflected in elevated TAR values. When lower insulin doses than those recommended were repeatedly administered, and hyperglycaemia persisted, the algorithm continued to increase recommended insulin doses, as the injected dose was not fully incorporated into the update mechanism. This pattern suggests that repeated disagreement between recommended and administered doses may contribute to progressive parameter drift when hypo- or hyperglycaemia persists.

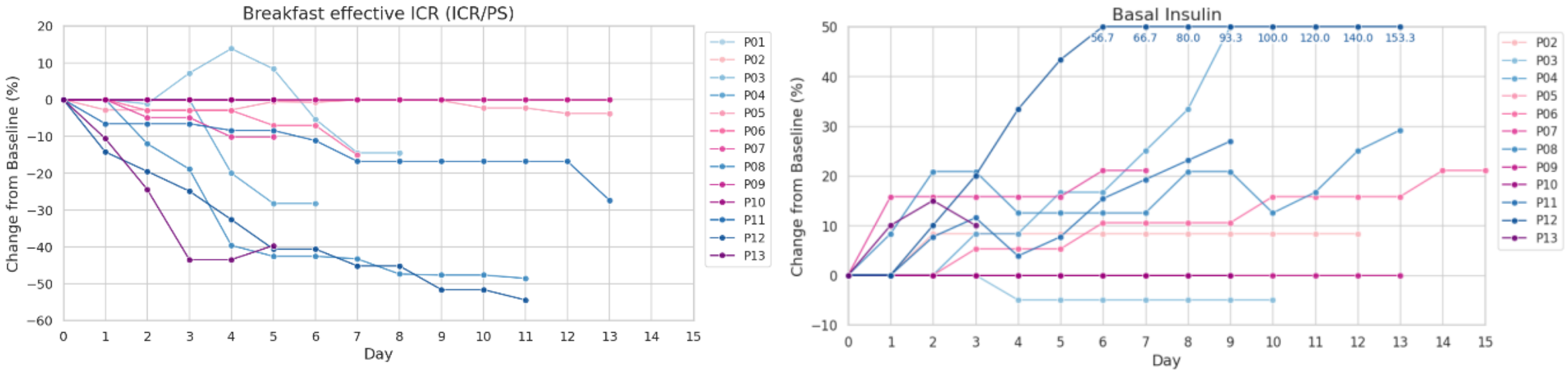

***Figure 5.*** *Participant-specific evolution of ABBA-adapted insulin parameters during the intervention phase. Changes from baseline in effective insulin dosing parameters across the intervention period for each participant (P01–P13). Panels show percentage change in effective insulin-to-carbohydrate ratio (ICR/PS) for breakfast and basal insulin adjustments. Effective parameters reflect ABBA-adapted values incorporating the physiologic state (PS) factor. Each line represents an individual participant, and the x-axis indicates the study day during the intervention phase. Negative values correspond to reductions in effective insulin requirements, whereas positive values indicate increases.*

## Tertiary endpoint

Detailed CGM-derived and treatment-related outcomes are summarised in **Table 3**. Overall, tertiary endpoints remained broadly stable between standard care and the ABBA intervention. Mean glucose decreased slightly from 9.8 ± 2.1 to 9.7 ± 2.1 mmol/L, while glucose variability metrics were essentially unchanged, including coefficient of variation and MAGE. Hyperglycaemia-related measures showed small favourable trends, with HBGI decreasing from 10.3 ± 6.4 to 9.8 ± 6.5, whereas hypoglycaemia-related indices remained stable, including LBGI (0.6 ± 0.4 vs 0.6 ± 0.6). Mean TDI decreased from 44.3 ± 21.0 to 42.0 ± 20.8 U, mainly driven by a reduction in basal insulin from 19.3 ± 9.6 to 17.6 ± 10.4 U, while rapid-acting insulin remained largely unchanged (25.0 ± 14.5 vs 24.5 ± 12.1 U). CHO intake was also similar between phases, with a mean CHO per meal of 54.9 ± 22.7 g during standard care and 55.5 ± 18.4 g during the intervention.

| **Outcome** | **Control**<br>Standard Treatment<br>Week 2 | **Intervention**<br>ABBA<br>Week 4 | **Difference**<br>**Mean (95% CI)** |
| --- | --- | --- | --- |
| TIR, % | 57.2 ± 25.0 | **58.7 ± 25.1** | +1.5 (-3.7, 6.7) |
| TBR I, % | **2.0 ± 1.7** | 2.3 ± 2.9 | +0.3 (-1.5, 2.2) |
| TBR II, % | 0.4 ± 0.4 | 0.4 ± 0.5 | -0.1 (-0.3, 0.5) |
| TAR I, % | 40.9 ± 25.3 | **39.0 ± 25.0** | -1.8 (-7.4, 3.8) |
| TAR II, % | 17.8 ± 14.1 | **16.2 ± 15.1** | -1.5 (-7.3, 4.2) |
| Mean glucose, mmol/l | 9.8 ± 2.1 | **9.7 ± 2.1** | -0.1 (-0.7, 0.5) |
| Median Glucose, mmol/l | 9.4 ± 2.1 | 9.4 ± 2.3 | -0.02 (-0.7, 0.6) |
| CV glucose, % | 33.3 ± 9. 2 | 33.3 ± 9.4 | +0.02 (-2.3, 2.3) |
| Maximum glucose, mmol/l | **19.2 ± 4.3** | 19.3 ± 3.4 | +0.1 (-1.0, 1.2) |
| Minimum glucose, mmol/l | 2.8 ± 0.7 | **2.7 ± 0.7** | -0.1 (-0.6, 0.4) |
| Glucose Variability, mmol/l | 3.3 ± 1.2 | 3.3 ± 1.1 | -0.1 (-0.3, 0.1) |
| Calculated HbA1c, % | 7.8 ± 1.3 | **7.7 ± 1.2** | -0.1 (-0.4, 0.3) |
| LBGI | 0.6 ± 0.4 | 0.6 ± 0.6 | +0.05 (-0.2, 0.3) |
| HBGI | 10.3 ± 6.4 | **9.8 ± 6.5** | -0.4 (-2.3, 1.4) |
| AUC | 95462.2 ± 20205.9 | **92177.9 ± 21338.3** | -3284.4 (-10574.9, 4006.1) |
| MAGE | 7.4 ± 2.5 | **7.3 ± 2.4** | -0.2 (-0.8, 0.5) |
| TBR II events | **0.6 ± 0.8** | 0.9 ± 1.6 | +0.3 (-0.6, 1.2) |
| TBR I events | **4.2 ± 3.4** | 4.5 ± 4.4 | +0.2 (-2.0, 2.5) |
| TAR I events | **18.2 ± 9.7** | 18.8 ± 10.9 | +0.6 (-2.8, 4.1) |
| TAR II events | 6.8 ± 5.1 | **6.3 ± 5.6** | -0.5 (-2.2, 1.3) |
| Carbohydrate Intake, grams | 1238.7 ± 592.3 | 1164.7 ± 494.2 | -74.0 (-260.8, 112.9) |
| Mean carbohydrate per meal, grams | 54.9 ± 22.7 | 55.5 ± 18.4 | +0.6 (-6.4, 7.6) |
| Mean TDD Rapid Insulin | 25.0 ± 14.5 | **24.5 ± 12.1** | -0.6 (-7.1, 5.9) |
| Mean TDD Slow Insulin | 19.3 ± 9.6 | **17.6 ± 10.4** | -1.7 (-5.7, 2.3) |
| Mean TDD All Insulins | 44.3 ± 21.0 | **42.0 ± 20.8** | -2.2 (-9.0, 4.5) |
| CV TDD Rapid Insulin | 30.1 ± 17.6 | **28.1 ± 19.9** | -2.0 (-18.8, 14.8) |
| CV TDD Slow Insulin | **20.5 ± 36.5** | 29.5 ± 32.9 | 9.0 (-20.7, 38.8) |
| CV TDD All Insulins | **17.7 ± 12.6** | 23.4 ± 16.1 | 5.7 (-5.9, 17.3) |

***Table 3.*** *CGM-derived outcomes for standard care (week 2) and the ABBA intervention (week 4), with differences reported as Mean (95% CI) for all evaluable participants (n=13). TIR: time-in-range (70–180 mg/dL or 3.9–10 mmol/L), TBR: time-below-range (TBR I: less than 70 mg/dL or 3.9 mmol/L; TBR II: less than 54 mg/dL or 3.0 mmol/L), TAR: time-above-range (TAR I: greater than 180 mg/dL or 10 mmol/L; TAR II: greater than 250 mg/dL or 13.9 mmol/L), CV: coefficient of variation, HbA1c:haemoglobin A1c, LBGI: low blood glucose index, HBGI: high blood glucose index, AUC: area under the curve, MAGE: mean amplitude of glycaemic excursions, CHO: carbohydrate, TDD: total daily dose.*

Structured questionnaires indicated that participants (Group A; M/F=2/5) consistently provided higher scores than those with insufficient adherence (Group B; M/F=4/1). Algorithm adequacy rating was largely neutral to negative in Group B but shifted toward more positive evaluations in Group A, and perceptions of ABBA’s dose adequacy were notably more heterogeneous (***Figure 6***).

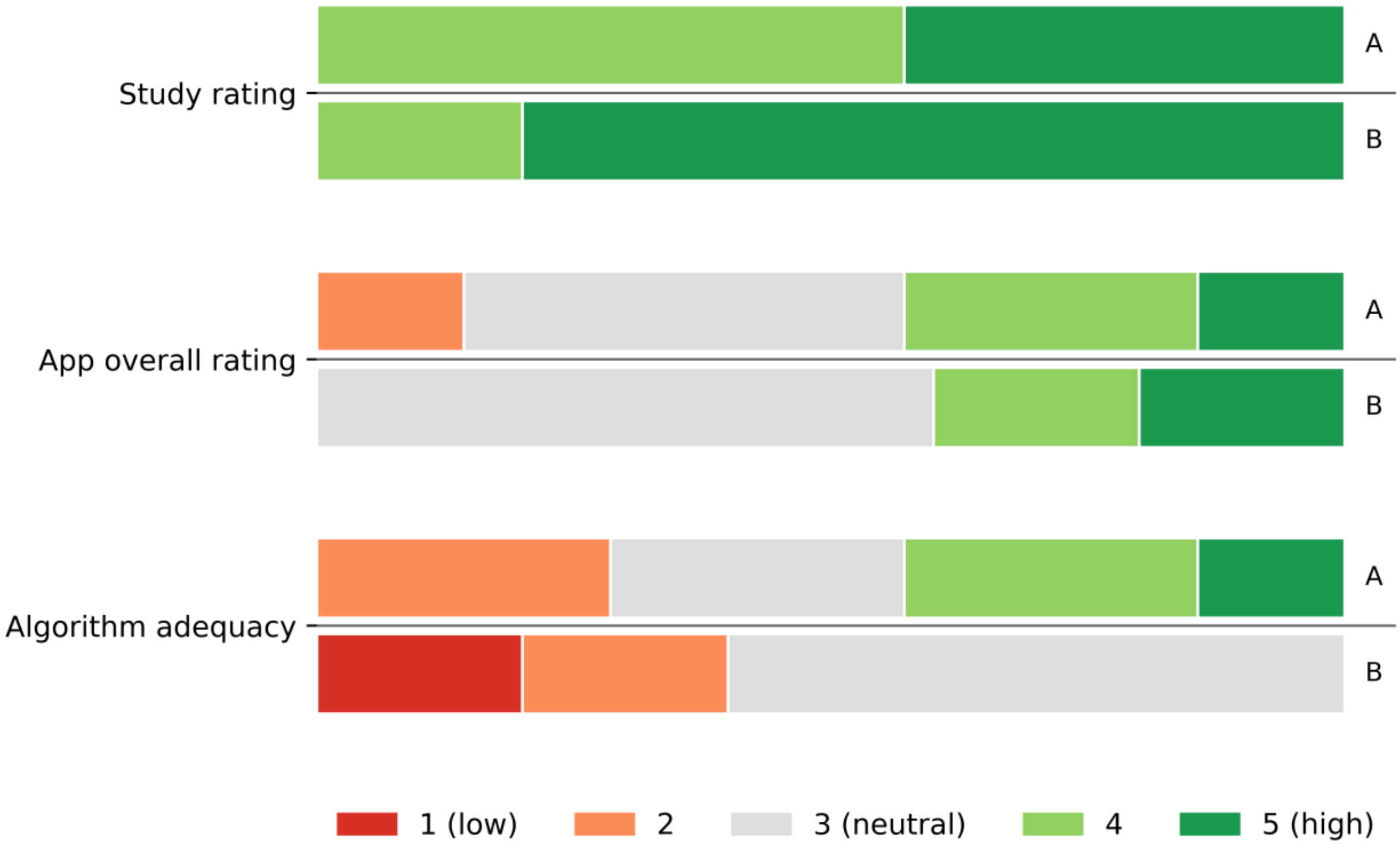

***Figure 6***. *Stacked Likert bar plots comparing responses from Groups A (n=7) and B (n=5) across three evaluation domains: Study Rating, App Overall Rating, and Algorithm Adequacy. Each bar represents the distribution of responses on a five-point Likert scale (1 = low, 3 = neutral, 5 = high), with identical colour coding applied across groups. Horizontal separators delineate the two groups within each question to facilitate visual comparison of response patterns. Group A: mean overall adherence ≥75%; Group B: participants with mean overall adherence <75%. P01 is excluded from the calculation of the mean overall adherence because it never requested basal insulin; thus, it is excluded from this plot as well.*

# Discussion

This first-in-human study provides an initial clinical feasibility signal for ABBA as an RL–based decision-support system for adults with T1D treated with MDI. ABBA could be integrated into participants’ daily self-management workflow, and no adverse events or device-related safety concerns were observed during the intervention period. Although glycaemic improvements in the overall cohort were modest and did not reach statistical significance, the overall direction of change was favourable, particularly for hyperglycaemia-related metrics, and participants with higher adherence to ABBA recommendations tended to show more favourable glycaemic changes. Notably, even over this short study period, the trend toward improved TIR was observed alongside a downward trend in TDD, suggesting more efficient distribution and use of insulin therapy rather than an increase in insulin requirements. This pattern was not accompanied by an increase in TBR.

This pattern is clinically plausible for an adaptive system and is also consistent with the work by Castle et al. [14], where benefit appeared greater among participants who followed recommendations more consistently. More broadly, these findings are compatible with a central feature of RL: adaptation occurs iteratively, requires repeated feedback over time, and may therefore be only partially expressed during a short intervention period [24]. In this sense, the present study can be viewed as a bridge between prior in-silico validation and longer-term clinical evaluation. Importantly, ABBA is computationally efficient [24] and does not require an AI expert for its initialisation, supporting its scalability and real-world applicability. ABBA can operate under sparse user-entered glucose conditions, which may increase accessibility compared with systems requiring CGM integration and may be particularly relevant for populations not using advanced diabetes technologies.

A central finding of this feasibility study was not only whether participants followed ABBA recommendations, but how and when they diverged from them. Disagreement was structured by meal and CHO context, and activity, suggesting that real-world human-algorithm interaction may be an important determinant of adaptive decision-support system performance. These findings suggest that, in adaptive decision-support systems, performance may depend not only on algorithm design but also on the consistency with which users follow recommendations, highlighting adherence as an intrinsic component of the learning loop rather than an external behavioural factor. To better understand the causes of these divergence patterns, future studies should incorporate targeted questionnaires or structured user-feedback assessments to capture the reasons underlying deviations from algorithm-generated recommendations.

The study identified an important limitation of the current algorithm implementation: the parameter-update trajectories suggest that such repeated disagreement may influence subsequent algorithm adaptation. In some participants, when lower insulin doses than those recommended were repeatedly administered, and hyperglycaemia persisted, the algorithm continued to increase recommended doses because the actually injected dose was not fully incorporated into the update mechanism. This mismatch between recommended and delivered doses may have introduced bias into the learning process and contributed to parameter drift in some cases. These findings highlight a clear development priority for future versions of ABBA: explicit integration of participant-administered insulin feedback into the learning loop, alongside additional guardrails for basal insulin and bounded update steps. A second implication concerns physical activity. In the current study, activity-related information was recorded as contextual data, and the disagreement analysis indicated that activity sometimes coincided with bolus delivery lower than the recommended. This supports the clinical relevance of activity-aware decision support and suggests that pre-announced physical activity should also be integrated directly into future versions of the algorithm.

Several limitations of the study should also be acknowledged. The sample size was small, the study was conducted at a single centre, and the intervention period was short, all of which limit statistical power and generalisability. Several participants were excluded from the final analysis for protocol- and technical-related reasons, highlighting the practical challenges of implementing digital decision-support systems in real-world settings. In addition, although the application presents the evolution of effective ICR, CF, and basal insulin over time, the RL process itself remains only partially interpretable from a clinical perspective. In other words, the clinician and participant can observe the updated parameters but not fully understand the motivations underneath the algorithm’s decision-making process. This limited transparency may affect participant and clinician trust, complicate implementation, and become increasingly relevant in larger-scale effectiveness studies, where confidence in the system may depend not only on performance but also on how understandable and predictable its recommendations appear in practice. Finally, although ABBA has been validated in-silico in both type 1 and type 2 diabetes, the present clinical study included only adults with T1D, and the findings cannot therefore be directly generalised to other populations. To address these limitations, the MELISSA trial[1] has been initiated. This multinational, multicentre, randomised controlled study will evaluate ABBA’s efficacy over four months in adults with type 1 and type 2 diabetes on intensive insulin therapy, with the primary objective of demonstrating superiority to standard of care. By extending both duration and scale, MELISSA will provide more robust evidence required to confirm ABBA’s clinical value and scalability.

In conclusion, ABBA demonstrated feasibility for supporting glycaemic management in MDI-treated diabetes under sparse glucose conditions. While short-term improvements were modest, they are consistent with the adaptive nature of RL systems that improve progressively over time. Adherence-dependent trends and structured disagreement patterns suggest that real-world human–algorithm interaction is a key determinant of system performance. Furthermore, participant-specific parameter adaptation underscores the ability of the system to individualise insulin dosing over time. Together, these findings identify adherence-aware learning, integration of administered-dose feedback, and incorporation of contextual factors as key priorities for the next clinical iteration, and provide a clear rationale for further refining the algorithm and evaluating it in larger, longer controlled studies.

## Data Availability

The datasets generated during and/or analysed during the current study are available from the corresponding author on reasonable request.

# Acknowledgements

The authors thank all participants for their time, commitment, and valuable contribution to this study.

# Funding

Co-funded by the European Union and the Swiss Confederation-State Secretariat for Education, Research, and Innovation (SERI) within the Mobile Artificial Intelligence Solution for Diabetes Adaptive Care (MELISSA) (**Grant Number: 101057730**), with contributions of the Clinical Research Center, University Hospital and Faculty of Medicine, Geneva.

# Author Contributions

C.K. S.P., and K.G. contributed to the design and run of the trial. M.P., L.B., and S.M. developed the algorithm. M.P. and M.L. analysed the data. M.P. wrote the first draft of the manuscript. All the authors reviewed and edited the manuscript. All authors approved the final version of the manuscript.

# Conflict of Interest

The authors declare no competing interests.

[1] https://www.melissa-diabetes.eu/